\documentclass[aps,pra,twocolumn,superscriptaddress,nofootinbib]{revtex4-2}
\usepackage{amsmath,amssymb,amsthm,bm,graphicx}
\usepackage[colorlinks=true,allcolors=blue]{hyperref}

\theoremstyle{remark}

\begin{document}

\title{Fixing quantum measurement outcomes with a future boundary}

\author{Usama Kadri}
\affiliation{Department of Mathematics, Cardiff University, Cardiff CF24 4AG, United Kingdom}

\date{\today}

\begin{abstract}
Time-symmetric formulations of quantum mechanics allow a future boundary state to select measurement outcomes. I ask what such a boundary must contain. For a single measurement, a typical (Haar-random) boundary is enough: realising the record with the smallest ratio of backward to forward share reproduces the Born rule exactly. Two-outcome statistics cannot identify this rule, because a rule that reproduces every two-outcome Born probability can still exceed the Tsirelson bound when applied to joint records. For quantum jumps in continuous time, a normalised boundary is not enough. The jump thresholds must be independent unit exponentials, which requires an extra Gamma-distributed scale, or equivalently a Poisson random measure that fixes whole trajectories. A classical resonant triad approximates the selection rule only when fine-tuned. Finally, within specified models, the NIST loophole-free Bell-test data limit trial-to-trial memory in the boundary clocks to $\rho\lesssim0.12$ and a shared clock component to a median 95\% limit of $0.07$.
\end{abstract}

\maketitle

\section{Introduction}
Quantum mechanics can be written time-symmetrically, with one state evolving forward from the past and another evolving backward from the future \cite{ABL1964,AharonovVaidman2008}. Aharonov, Cohen, Gruss and Landsberger proposed that the backward state selects the outcome of every measurement \cite{Aharonov2014}. Their proposal recovers the Born rule only if the final states are themselves distributed according to the Born weights. The transactional interpretation has a similar structure \cite{Cramer1986,CramerMead2020}.

The Born weights need not be placed in the boundary. Give each record $m$ a forward share $Q_m$, its Born weight, and a backward share $w_m$ from the future boundary, and realise the record with the smallest $w_m/Q_m$. If the boundary is typical, this selects record $m$ with probability exactly $Q_m$. The rule is the exponential race, or Gumbel-max identity \cite{Luce1959,Yellott1977,Huijben2023}. I use it as a representation of the Born rule, not a derivation of it.

This paper asks what a future boundary must contain if it is to fix outcomes, and what experiments can say about it. Section~\ref{sec:rep} shows that one typical boundary suffices for single measurements. Section~\ref{sec:blind} shows that two-outcome data cannot single out this rule. Section~\ref{sec:triad} tests whether a classical resonant triad can implement it. Section~\ref{sec:clocks} turns to quantum jumps and shows that their waiting times need more than a normalised boundary. Section~\ref{sec:bounds} uses the NIST Bell-test records to constrain boundaries that are not typical.

With a typical boundary, every construction here reproduces standard quantum statistics. The result is therefore an interpretation in which outcomes are fixed in advance, not a new dynamics; the data constrain departures from typicality, not the interpretation itself. Derivations and numerical details are in the Supplemental Material, and the MATLAB scripts that reproduce the results are openly available \cite{Code}.

\section{Selecting outcomes with a future boundary}\label{sec:rep}
Detectors have finite resolution, so every experiment has a finest list of possible outcomes. I call these \emph{records}. Where click times are resolved, a record includes the time bin of each click; for sequential measurements it is a whole history. The records form an orthonormal basis $\{|m\rangle\}_{m=1}^d$, and any coarser outcome is a union of records.

The prepared state $|\psi\rangle$ gives each record a forward share $Q_m=|\langle m|\psi\rangle|^2$, its Born weight. A future boundary $|\phi\rangle$ gives it a backward share $w_m=|\langle\phi|m\rangle|^2/\langle\phi|\phi\rangle$. I call the boundary \emph{typical} if its direction is uniformly (Haar) distributed. The shares are then uniform on the simplex, $(w_1,\dots,w_d)\sim\mathrm{Dirichlet}(1,\dots,1)$. The experimenter's measurement strategy is chosen independently of $|\phi\rangle$, although in an adaptive experiment later settings may depend on earlier outcomes.

The realised record is the one with the smallest ratio of backward to forward share,
\begin{equation}
m^*=\arg\min_{m:\,Q_m>0}\frac{w_m}{Q_m}.
\label{eq:rule}
\end{equation}
Records with $Q_m=0$ are never realised. For a typical boundary this rule gives
\begin{equation}
P(m^*=m)=Q_m
\label{eq:born}
\end{equation}
for every state and every record basis. To see this, write the uniform shares as $w_m=E_m/\sum_jE_j$, with independent unit exponentials $E_m$. The common normalisation does not change the minimiser, so $m^*$ is the first of the independent exponential clocks $T_m=E_m/Q_m$, which have rates $Q_m$. The first of several independent exponential clocks belongs to channel $m$ with probability proportional to its rate, which is Eq.~\eqref{eq:born}. The minimum value of $w_m/Q_m$ is distributed as $\mathrm{Beta}(1,d-1)$, independently of which record wins; the proof is in the Supplemental Material. This is the exponential race, or Gumbel-max identity \cite{Luce1959,Yellott1977,Huijben2023,Devroye1986}.

Because the rule acts on the finest records, it is consistent under coarse-graining and applies unchanged to histories. With a typical boundary all joint statistics are those of quantum mechanics, including the Tsirelson bound \cite{Cirelson1980}, GHZ correlations \cite{GHSZ1990,Mermin1990} and violations of non-contextuality inequalities \cite{KochenSpecker1967,KCBS2008}. For a fixed boundary, one party's outcome can depend on the other's setting, as Bell's theorem requires \cite{Bell1964}; the dependence averages out over typical boundaries.

\section{Two-outcome data cannot identify the rule}\label{sec:blind}
Rule~\eqref{eq:rule} belongs to a larger family, $m^*=\arg\max_m[\log Q_m+\eta_m]$, with independent, identically distributed noise $\eta_m$. Rule~\eqref{eq:rule} is the case $\eta_m=-\log E_m$, which is Gumbel noise. For two outcomes, $P(1)=F(\log Q_1/Q_2)$, where $F$ is the distribution function of $\eta_1-\eta_2$. Binary Born statistics therefore require only that $\eta_1-\eta_2$ be logistic, and many noise laws have that property. With three or more outcomes this is no longer so: Born probabilities for every set of alternatives require Gumbel noise, under the regularity assumptions of Yellott \cite{Yellott1977}.

The product rule, $\arg\max_mQ_mw_m$, shows how large the difference can be. Its noise is reflected Gumbel, whose difference is also logistic, so it reproduces every binary Born probability. With more records it fails, in simulations with $2\times10^6$ samples:
\begin{itemize}
\item Born weights $(0.5,0.3,0.2)$ become $(0.533,0.298,0.170)$, in agreement with the analytic value;
\item the Bell state $(|HH\rangle+|VV\rangle)/\sqrt2$, with four joint records, gives a CHSH value of $3.494$, above the Tsirelson bound $2\sqrt2$;
\item maximally entangled qutrits with the optimal settings give a CGLMP value $I_3=3.851$ \cite{CGLMP2002}, against the quantum value $2.873$ and the maximum over states $2.915$ \cite{Acin2002}.
\end{itemize}
Rules outside the family can fail even for two outcomes. The ABL rule \cite{ABL1964}, $P(m)\propto Q_mw_m$, averaged over independently Haar-sampled post-selections, turns $(0.75,0.25)$ into $(0.676,0.324)$. This does not conflict with Ref.~\cite{Aharonov2014}, where the final states are weighted physically rather than sampled independently.

\section{Can a classical resonant triad implement the rule?}\label{sec:triad}
If the forward and backward waves of a record pumped a detector mode coherently, the first detector to cross threshold would follow the product rule, which is excluded above. In an acoustic--gravity triad, however, a large wave can act as a nearly constant catalyst while energy passes from a source mode to a newborn mode \cite{KadriStiassnie2013,ZuccoliKadri2025}. I take the forward wave as the acoustic source $A$, with $|A(0)|^2=Q_m$; the backward wave as the catalyst $S_+$, with $|S_+|^2=S_0^2w_m$; and the newborn wave $S_-$ as the mode absorbed by a detector at rate $G$. A channel fires when its absorbed energy reaches $K$.

The amplitude equations are those of Kadri and Akylas \cite{KadriAkylas2016}, with the cross-term coefficient corrected by a factor of two \cite{Andrade2025}:
\begin{align}
\dot A&=i\gamma A+c_1S_+S_-,\nonumber\\
\dot S_\pm&=-c_2AS_\mp^*-ik\left(|S_\pm|^2-2|S_\mp|^2\right)S_\pm,
\end{align}
with $c_1=2c_2=\omega_n\omega^2\alpha/4$, $k=\omega^7\alpha^2/64$, and an absorption term $-\tfrac12GS_-$. The catalyst detunes the triad through its own intensity: the phase mismatch is $\Delta=\gamma-k|S_+|^2$ \cite{Andrade2025}. Far from resonance, with $\gamma=0$, the threshold time is
\begin{equation}
T_m=\frac{KR^2}{G}\,\frac{w_m}{Q_m},\qquad R=\frac{kS_0}{c_2},
\end{equation}
which is the race.

\begin{figure*}[t]
\includegraphics[width=\textwidth]{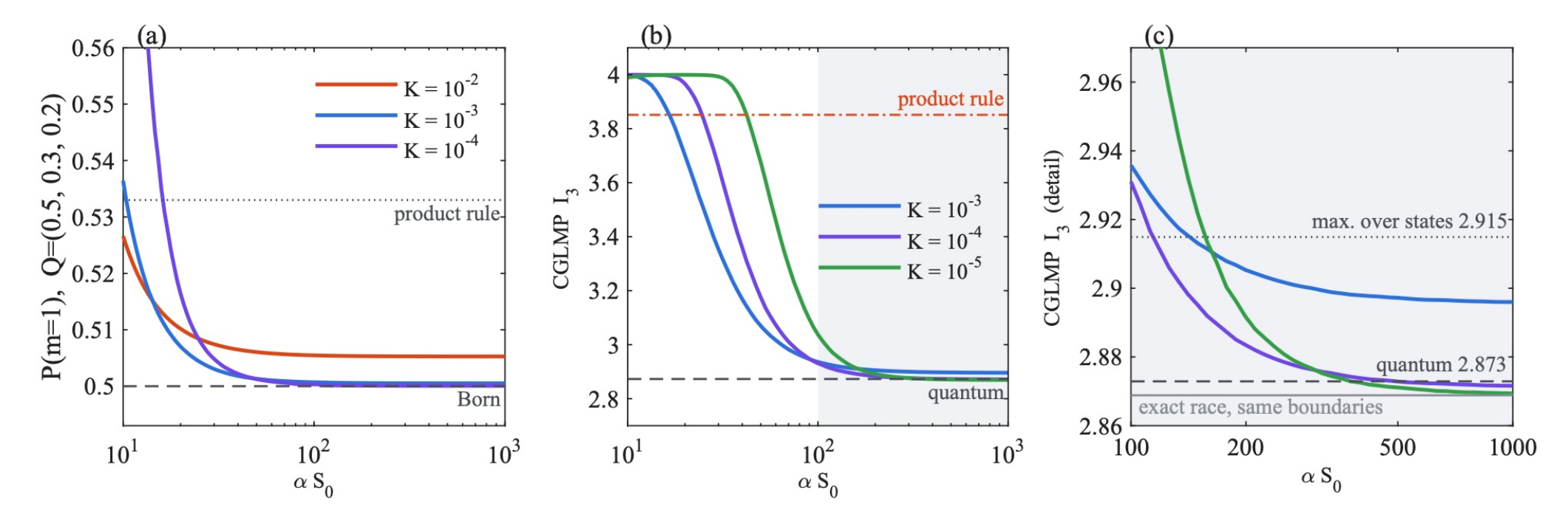}
\caption{The self-detuned triad with the coefficients of Refs.~\cite{KadriAkylas2016,Andrade2025} ($n=0$, $\kappa=1$, $\gamma=0$, $G=0.1$), far from resonance, with exact threshold times. (a)~Frequency of the first outcome for Born weights $(0.5,0.3,0.2)$, for three thresholds $K$: an exact integral over all boundaries, with no sampling. (b)~CGLMP value for maximally entangled qutrits for three thresholds ($10^5$ boundaries per setting, the same at every $\alpha S_0$; standard error about $0.003$). (c)~Detail of (b); the exact race evaluated on the same boundaries gives $2.869$.}
\label{fig:triad}
\end{figure*}

I solve the undepleted equations exactly: the absorbed energy has a closed form and increases strictly, so each threshold time is unique and is found to machine precision (Supplemental Material). The result is not robust (Fig.~\ref{fig:triad}). Near resonance the triad is far from the race: for one party $P(m=1)$ reaches $0.887$ at $\alpha S_0\approx1.7$, and in the qutrit Bell test $I_3$ approaches its algebraic maximum of 4, the value obtained by always realising the most probable record. Far from resonance the outcome frequencies approach, but do not reach, the Born values: for one party they level off at $0.5053$, $0.5005$ and $0.5001$ for $K=10^{-2}$, $10^{-3}$ and $10^{-4}$, a bias roughly proportional to $K$. In the Bell test, with $K=10^{-3}$, $I_3$ falls below the maximum over states, $2.915$, at $\alpha S_0\approx150$ and levels off near $2.896$, $0.027$ above the race evaluated on the same boundaries. With $K\le10^{-4}$ it approaches the race value within $0.003$ by $\alpha S_0=1000$. A linear mismatch $\gamma$ biases the outcome. The threshold must lie in a window: far below the smallest Born weight, or rare records are suppressed, yet large enough that the decision takes many detuning periods, or an early transient that follows the product rule decides. Depletion is small in the working regime (Supplemental Material).

The model also fails for single quanta. By the Manley--Rowe relations \cite{ManleyRowe1956}, one quantum of the newborn wave uses up a whole photon, so a single photon cannot deposit a fraction $K$ of its energy. Two ways of keeping the boundary in the selection both fail. If the boundary enters the jump rates, with rates $\propto Q_m/w_m$, Born statistics are lost already for two outcomes: $(0.7,0.3)$ becomes $(0.639,0.361)$. A classical threshold without collapse makes both detectors behind a 50/50 beam splitter fire for every photon, contrary to single-photon anticorrelation \cite{Grangier1986}. These statements concern this model, not all models. They show that matching a first-threshold time does not by itself give a consistent account of measurement.

\section{Quantum jumps need a clock}\label{sec:clocks}
Rule~\eqref{eq:rule} fixes which record occurs, but not when. For a quantum jump, the timing matters as well.

\paragraph{The first jump.} Let $h_m(t)$ be the jump rate (hazard) into channel $m$, computed from the normalised no-jump state \cite{Dalibard1992,Dum1992,Carmichael1993,PlenioKnight1998}. It depends only on the system's dynamics. Suppose each channel has a threshold $E_m$, fixed in advance, and
\begin{equation}
\text{channel } m \text{ fires when } \int_0^t h_m(s)\,ds=E_m .
\label{eq:clock}
\end{equation}
Only one channel fires, because a jump is one quantum. Quantum mechanics requires the first-jump law $P(\text{no jump by }t)=\exp[-\sum_m\int_0^th_m]$, with channel $m$ chosen at rate $h_m$. Equation~\eqref{eq:clock} reproduces this for every set of hazard functions if and only if the thresholds $E_m$ are independent unit exponentials. Sufficiency is the standard competing-risks result. For necessity, take constant hazards $h_m=x_m$ on $[0,1]$: survival to $t=1$ is then $P(E_1>x_1,\dots,E_d>x_d)$, which must equal $e^{-\sum_mx_m}$ for all $x_m\ge0$, and that is the joint survival function of independent unit exponentials (Supplemental Material).

The words ``every set of hazard functions'' matter. A single experiment can be mimicked by other thresholds. For two equal, constant hazards, take $Z\sim\mathrm{Exp}(2)$, a fair winner $J$, $E_J=Z$ and $E_{\text{other}}=Z+1$. This reproduces the first jump exactly, but with hazards in the ratio $1:2$ it gives probability $0.432$ for the first channel instead of $1/3$.

\paragraph{A normalised boundary lacks a scale.} Independent unit exponentials can always be written as $E_m=Sw_m$, where the shares $w_m$ are uniform on the simplex and $S\sim\mathrm{Gamma}(d,1)$ is independent of them; conversely, $S=\sum_mE_m$ \cite{Devroye1986}. The scale $S$ cancels from the one-shot rule~\eqref{eq:rule}, but it sets the waiting times in Eq.~\eqref{eq:clock}. A quantum state is a ray, and its norm carries no information. A boundary that fixes jump times therefore needs one variable more than a quantum state, and I state this as a postulate.

\begin{figure}[t]
\includegraphics[width=\columnwidth]{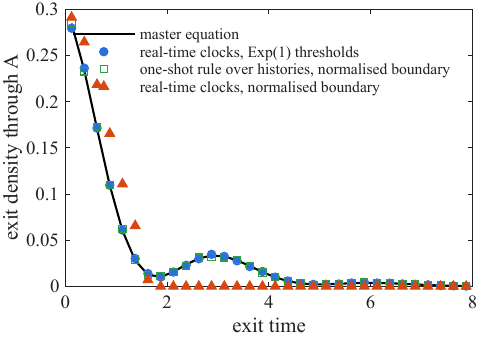}
\caption{A photon hopping between two coupled leaky cavities ($J=1$, detuning $0.5$, decay rates $0.3$ and $1.2$, photon starting in cavity A). The panel shows the exit density through A. Line: master equation. Circles: Eq.~\eqref{eq:clock} with independent unit exponentials. Squares: one-shot rule~\eqref{eq:rule} over time-binned histories with a normalised boundary. Triangles: Eq.~\eqref{eq:clock} with thresholds taken from a normalised boundary.}
\label{fig:clocks}
\end{figure}

Figure~\ref{fig:clocks} shows the difference for a photon hopping between two coupled leaky cavities, where the hazards depend on time and interfere. The master equation gives exit probabilities $(0.292,0.708)$ and mean exit time $1.563$. Independent exponential thresholds give $(0.292,0.708)$ and $1.561$, and the one-shot rule over time-binned histories gives $(0.293,0.707)$ and $1.563$. Thresholds taken directly from a normalised boundary, $E_m=w_m$, give $(0.280,0.720)$ and $0.939$.

\paragraph{Whole trajectories.} A trajectory with several jumps needs thresholds for every possible later jump, in channels that may depend on earlier outcomes. A single object supplies all of them: a Poisson random measure $N$ of unit intensity on time $t$, hazard level $u$ and channel $m$. After a jump at $t_\ell$, the next jump is the earliest point $(t,u,m)$ of $N$ with $t>t_\ell$ and
\begin{equation}
u<h_m(t\,|\,\mathcal H_{t_\ell}),
\label{eq:poisson}
\end{equation}
where $h_m$ is computed from the state after the last jump and $\mathcal H_{t_\ell}$ is the history so far. This is the thinning construction of point processes \cite{LewisShedler1979,Ogata1981,Bremaud1981}. Provided the hazards are nonnegative, predictable and locally integrable, and the number of jumps in finite time is finite, the resulting process has intensities $h_m$: it is the quantum-jump unravelling, whatever the dependence on earlier outcomes. Points of $N$ in disjoint regions are independent, so the thresholds of successive jumps are independent. The Gamma scale fixes one jump among finitely many channels; the Poisson measure fixes whole trajectories, has no free normalisation, and extends to continuous channel sets, where no Haar measure exists.

\begin{figure}[t]
\includegraphics[width=\columnwidth]{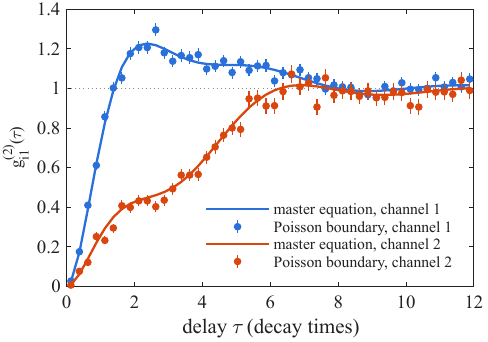}
\caption{A driven $\Lambda$ atom read off a single pre-fixed Poisson boundary, Eq.~\eqref{eq:poisson}. A jump into channel $j$ resets the atom to $|g_j\rangle$. Photon correlation $g^{(2)}_{i1}(\tau)$ after a click in channel $i=1,2$, including all later clicks. Lines: master equation. Points: one boundary realisation over $2\times10^5$ decay times.}
\label{fig:lambda}
\end{figure}

As a test, I drew $N$ once and in advance and read off whole trajectories of a driven $\Lambda$ atom, in which each jump resets the atom to the corresponding ground state (Fig.~\ref{fig:lambda}). Over three boundary realisations the emission rates are $(0.1521,0.0763)$, against $(0.1524,0.0762)$ from the master equation. The four cross-correlations $g^{(2)}_{ij}(\tau)$ agree with quantum regression, with $\chi^2$ between 39 and 72 over 48 bins, against 35 to 51 for a standard quantum-jump simulation with the same estimator. The strong dependence on the previous channel is reproduced.

\paragraph{What this shows.} These results state exactly what a future boundary must contain to fix quantum jumps. Mathematically, the construction is equivalent to fixing in advance the random numbers of a standard quantum-trajectory simulation. Reading them as a physical future boundary is an interpretation, not a new dynamics. Two limitations remain. The Poisson measure is defined over the channels of one unravelling, chosen by the measurement arrangement, and I have not shown that one boundary can serve every arrangement consistently. For space-like separated detections I use the one-shot rule over joint records, which gives the correct probabilities without ordering the events but is not a complete relativistic formulation.

\begin{table*}[t]
\caption{Constraints on non-typical boundaries. Each tests the stated departure within its model, not the interpretation.}
\label{tab:bounds}
\begin{ruledtabular}
\small
\begin{tabular}{p{0.17\textwidth}p{0.27\textwidth}p{0.25\textwidth}p{0.23\textwidth}}
Departure & Model & Data & Result\\
\hline
Clock law $F$ & independent clocks on refined records & lifetimes independent of resolution & $F(x)=1-e^{-x}$\\
Clock shape $k$ & $F(x)\simeq cx^k$ near zero & $^{56}$Mn to 29.8 lifetimes \cite{Norman1988} & $|k-1|\approx\delta/(72\text{--}101)$; needs counts\\
Clock memory $\rho$ & AR(1) Gaussian clocks & NIST per-trial records, $1.03\times10^9$ trials & $\rho<0.12$ at $10~\mu$s (95\%); $0.10$ without dispersion scaling\\
 & same & $10^9$ QRNG bits \cite{Stefanov2000} & $\rho\lesssim0.02$ per event (estimate)\\
Shared component $\varepsilon$ & covariance $(1-\varepsilon)I+\varepsilon uu^\dagger$, fixed $u$ & NIST per-setting counts, profile likelihood & direction-dependent 95\% limits over 64 directions: median $0.054$ (interquartile $0.035$--$0.11$); $0.070$ ($0.045$--$0.12$) with background and two-pair emission
\end{tabular}
\end{ruledtabular}
\end{table*}

\section{Experimental constraints}\label{sec:bounds}
With a typical boundary, the construction makes no prediction beyond quantum mechanics. Data can still constrain boundaries that are not typical. Each constraint below tests a specified departure within its model; none tests the interpretation itself (Table~\ref{tab:bounds}).

\paragraph{Clock law.} A measured lifetime should not depend on how finely the decay products are resolved. Suppose resolving them more finely splits each record into $d$ new records, each with hazard $\Gamma/d$ and an independent clock with distribution $F$. The survival is then $S_d(t)=[1-F(\Gamma t/d)]^d$. If this is the same for every $d$, and $F$ is continuous, then $F(x)=1-e^{-x}$ in units of integrated hazard: the function $-\ln(1-F)$ must be linear (Supplemental Material). A non-exponential clock with $F(x)\simeq cx^k$ near zero gives $S_d(t)\simeq\exp[-c\,d^{1-k}(\Gamma t)^k]$ at large $d$, so the lifetime drifts with resolution. For Gamma$(1.01)$ clocks it is $1.016$, $1.037$, $1.060$ and $1.085$ (in units of $1/\Gamma$) for $d=10$, $10^2$, $10^3$ and $10^4$. Decay data give only a conditional estimate. At $\Gamma t=29.8$, the range of the $^{56}$Mn measurement of Ref.~\cite{Norman1988}, a relative deviation $\delta$ in the survival corresponds to $|k-1|\approx\delta/72$ if $\Gamma$ is fitted over the first lifetime, or $\delta/101$ if it is fixed. A bound requires the original decay counts.

\paragraph{NIST data.} The NIST loophole-free Bell test \cite{Shalm2015,NISTdata} published, for every trial (one per $10~\mu$s), both settings and the laser slots in which each detector clicked. I used the six runs of Ref.~\cite{Shalm2015}, $1\,032\,279\,220$ trials in total. My per-setting counts exceed NIST's tables by $0.02$--$0.05\%$, because some of NIST's exclusions are not recorded in the files; both analyses below give the same results on NIST's own tables (Supplemental Material).

\paragraph{Clock memory.} Suppose the clocks of successive trials are correlated, forming an AR(1) complex-Gaussian sequence with coefficient $\rho$. For rare clicks this produces an excess of click pairs at lag $k$, $R_k\approx2\rho^{2k}/(1-\rho^{2k})$. At the pre-specified lag $k=1$, combining both parties and all runs gives $R_1=-0.006\pm0.016$ (measured). The per-run values scatter more than Poisson statistics allow ($\chi^2=23$ for 12 degrees of freedom); scaling the error accordingly gives the 95\% limit $\rho<0.12$ at $10~\mu$s, or $0.10$ without scaling. A scan over lags 1 to 1000 shows no significant excess ($p=0.09$). Stefanov \textit{et al.} saw no serial correlation in $10^9$ beam-splitter bits \cite{Stefanov2000}, which suggests $\rho\lesssim0.02$ per event in the same model; this is an estimate, not a fit.

\paragraph{Shared clock component.} Suppose instead that the clocks of different records within a trial share a component: the boundary has covariance $(1-\varepsilon)I+\varepsilon\,uu^\dagger$ on the pair records, for a fixed unit vector $u$. Pairs are rare (probability about $5\times10^{-3}$ per trial), and to leading order the race then gives $P(m)=Q_m/[1-\varepsilon+\varepsilon|\langle m|u\rangle|^2]$, so a nonzero $\varepsilon$ makes the marginals signal. I fitted the counts with a model of the experiment (pair state, pair probability, detection efficiencies and analyser angles; $\chi^2=3.8$ for 4 degrees of freedom) and computed the profile likelihood in $\varepsilon$. The 95\% upper limit depends on the direction $u$. Over 64 random directions the median limit is $0.054$, with interquartile range $0.035$--$0.11$ and range $0.016$--$0.20$; three directions are not constrained within $\varepsilon\le0.3$. Almost all of this constraint comes from no-signalling: the four measured marginal contrasts alone, with the other parameters held at the $\varepsilon=0$ fit, give nearly the same limits. Allowing for background clicks and two-pair emission raises the median to $0.070$ (interquartile range $0.045$--$0.12$). An exact finite-pair-probability calculation changes the limits by less than $1\%$, except for one weakly constrained direction ($+7\%$) (Supplemental Material).

\section{Discussion}
A typical future boundary can fix the outcome of every measurement and reproduce the Born rule exactly, through the exponential race. Two-outcome data cannot distinguish this rule from others; the product rule agrees with every binary Born probability yet exceeds the Tsirelson bound. A classical resonant triad can approximate the race, but only when fine-tuned, with a residual bias set by its threshold, and not for single quanta. To fix the times of quantum jumps as well, the boundary needs more than a quantum state: independent exponential thresholds, which require an extra scale, or a Poisson random measure that fixes whole trajectories. With such a boundary the picture is empirically equivalent to standard quantum mechanics. It is an interpretation in which outcomes are fixed in advance, and the NIST data constrain specified departures from it.

\paragraph{Free choice.} A fixed boundary assigns outcomes to every measurement strategy without determining which strategy is chosen, but the realised history can depend on the whole strategy. Consider a qubit $\cos(\pi/8)|0\rangle+\sin(\pi/8)|1\rangle$ measured in $z$ and then in $z$ or $x$, where the second setting may depend on the first outcome. All four strategies are represented in one eight-dimensional record space $|o_1\rangle|s_2\rangle|o_2\rangle$, with one common boundary, and each gives the Born frequencies. For a fixed boundary, however, the first outcome differs between two strategies with probability $2p_0p_1=0.25$ if their settings differ after both first outcomes, $2p_0p_1/(p_0+2p_1)=0.218$ if they differ only after $o_1=1$, and $0.135$ if only after $o_1=0$; here $p_{0,1}$ are the first-outcome probabilities (Supplemental Material). In particular, among boundaries that give $o_1=0$, changing only the setting planned for the branch that does not occur changes $o_1$ with probability $p_1/(p_0+2p_1)=0.128$. The step-by-step clocks of Sec.~\ref{sec:clocks} have no such dependence.

This dependence changes no observable frequency, and it is defined relative to the chosen identification of boundary variables across strategies; other identifications give the same Born statistics with different counterfactual correlations. A strategy fixed in advance could be matched by an ordinary contextual hidden variable, and a setting chosen in real time is never chosen in the branch that does not occur. The result is therefore whole-history contextuality compatible with free choice of strategy, not a demonstration of retrocausality. A related separation of retrocausal dependence from compelled choice was discussed by Aharonov, Cohen and Shushi \cite{Aharonov2016}.

Four questions remain open: the physical origin of the extra scale or Poisson boundary; whether one boundary can serve different unravellings of the same dynamics, and how a genuinely late choice relates to it; why a common identification of boundary variables across strategies should be preferred; and a relativistic formulation. On the experimental side, a decay-curve analysis with the original counts would test the clock law directly.

\section*{Data availability}
The NIST Bell-test data analysed here are publicly available \cite{NISTdata}. The MATLAB scripts that reproduce the results are openly available on Zenodo \cite{Code}.

\begin{acknowledgments}
AI tools were used in this work: Claude (Anthropic) in developing and checking the code and in drafting the manuscript, and ChatGPT (OpenAI) in critical reviews of drafts, where the two-hazard counterexample of Sec.~\ref{sec:clocks} arose. The author takes full responsibility for the content.
\end{acknowledgments}

\providecommand{\newblock}{\ }

\end{document}


\maketitle

Every number below is reproduced by the MATLAB scripts listed in Sec.~\ref{sec:code}, which are openly available on Zenodo (doi:10.5281/zenodo.24573413). Results are labelled \emph{computed} (simulation), \emph{derived} (algebra) or \emph{measured} (from experimental data).

\section{Proofs of the results in the main text}\label{sec:proofs}
\paragraph{Exponential race (main text, Sec.~II).} Let $(w_1,\dots,w_d)\sim{\rm Dirichlet}(1,\dots,1)$ and $Q_m\ge0$ with $\sum_mQ_m=1$. Claim: $m^*=\arg\min_{Q_m>0}w_m/Q_m$ equals $m$ with probability $Q_m$, and $\min_mw_m/Q_m\sim{\rm Beta}(1,d-1)$, independent of $m^*$, where $d$ counts all records.

Proof. Write $w_m=E_m/\sum_jE_j$ with independent unit exponentials $E_m$; the normalisation does not change the minimiser. For $Q_m>0$, the variables $T_m=E_m/Q_m$ are independent exponentials with rates $Q_m$, so $m^*=m$ with probability $Q_m$. The minimum $M=T_{m^*}$ is a unit exponential, because the rates sum to one, and it is independent of $m^*$. By memorylessness, the residuals $T_j-M$ ($j\neq m^*$) are independent exponentials with rates $Q_j$, independent of $M$ and $m^*$, so the $Q_j(T_j-M)$ are unit exponentials. Since $\sum_jQ_j=1$,
\begin{equation}
\sum_jE_j=M+\sum_{j\neq m^*,\,Q_j>0}Q_j(T_j-M)+\sum_{Q_j=0}E_j\equiv M+G ,
\end{equation}
where $G$ is a sum of $d-1$ independent unit exponentials, independent of $M$. Hence $\min_mw_m/Q_m=M/(M+G)\sim{\rm Beta}(1,d-1)$, independent of $m^*$.

\paragraph{Two-outcome data (Sec.~III).} Within rules $\arg\max_m[\log Q_m+\eta_m]$ with i.i.d.\ noise, agreement with all binary Born probabilities requires only that $\eta_1-\eta_2$ be logistic, and does not determine the noise law. Agreement for every set of three or more alternatives requires Gumbel noise, under the independence and regularity assumptions of Yellott (1977).

\paragraph{First-jump thresholds (Sec.~V).} Let the thresholds $(E_1,\dots,E_d)$ be a random vector independent of the hazards. Claim: the first jump defined by Eq.~(5) of the main text has the competing-hazard law for every choice of nonnegative, locally integrable hazards if and only if the $E_m$ are independent unit exponentials. Sufficiency is the standard competing-risks result. For necessity, take constant hazards $h_m=x_m\ge0$ on $[0,1]$. Survival to $t=1$ is $P(E_1>x_1,\dots,E_d>x_d)$, which must equal $e^{-\sum_mx_m}$ for every $x\in[0,\infty)^d$; this is the joint survival function of independent unit exponentials. The two-hazard example in the main text shows that the quantifier ``every'' cannot be dropped.

\paragraph{Gamma scale (Sec.~V).} If $(w_m)\sim{\rm Dirichlet}(1,\dots,1)$ and $S\sim{\rm Gamma}(d,1)$ are independent, then $E_m=Sw_m$ are independent unit exponentials. Conversely, independent unit exponentials factorise uniquely in this way, with $S=\sum_mE_m$ independent of $w$ (Devroye 1986, Ch.~V).

\paragraph{Poisson boundary (Sec.~V).} Let $N$ be a Poisson random measure of unit intensity on $[0,\infty)\times[0,\infty)\times\mathcal M$ (time, hazard level, channel), with $\mathcal M$ carrying its reference measure. If the hazards $h_m(t\,|\,\mathcal H_{t^-})$ are nonnegative, predictable and locally integrable, and the counting process is nonexplosive, then the points of $N$ with $u<h_m(t\,|\,\mathcal H_{t^-})$ form a marked point process with intensities $h_m$ (thinning; Lewis and Shedler 1979, Ogata 1981, Br\'emaud 1981). Its law is therefore that of the quantum-jump unravelling with these hazards, including any dependence of the channels on earlier outcomes.

\paragraph{Refinement (Sec.~VI).} Let $F$ be a continuous distribution function on $[0,\infty)$ and $S_d(t)=[1-F(\Gamma t/d)]^d$. Claim: if $S_d$ does not depend on $d$ for every positive integer $d$, then $F(x)=1-e^{-cx}$, and fixing units of integrated hazard gives $c=1$. Proof: let $G=-\ln(1-F)$, which is nondecreasing. Invariance means $G(x)=dG(x/d)$ for all integers $d$, hence $G(qx)=qG(x)$ for all positive rationals $q$, and monotonicity gives $G(x)=xG(1)$. The claim applies to refinements that create new records with their own clocks; merely splitting a hazard mathematically does not.

\section{The self-detuned triad}\label{sec:triad}
\paragraph{Equations.} With $n=0$ and $\kappa=1$ ($\omega_n=\pi/2$, $\omega^2=1+\pi^2/4$), the coefficients are $c_1=2c_2=\omega_n\omega^2\alpha/4$ and $k=\omega^7\alpha^2/64$. The amplitude equations are those of Kadri and Akylas (2016), with the cross term $-2|S_\mp|^2$ as corrected by Andrade \textit{et al.} (2025); the 2016 paper printed $-4$. Results obtained with the uncorrected coefficient are superseded. For $S_+=s\,e^{-iks^2T}$ held constant (undepleted) and $B=S_-e^{-iks^2T}$,
\begin{equation}
\dot A=i\gamma A+c_1sB,\qquad \dot B=-c_2sA+\left(iks^2-\tfrac12G\right)B,
\end{equation}
so the mismatch is $\Delta=\gamma-ks^2$ (derived). With $\gamma=0$ and $|\Delta|\gg c_2s,G$, the forced response is $|B|^2=c_2^2s^2Q/\Delta^2$, and the absorption rate is $G|B|^2=GQ_m/(R^2w_m)$ with $R=kS_0/c_2$. This gives $T_m=(K/G)R^2w_m/Q_m$ (derived). The linear system has the exact solution $B(t)=c\,(e^{\lambda_1t}-e^{\lambda_2t})$, with $\lambda_{1,2}$ the eigenvalues of its $2\times2$ matrix and $c=-c_2s\sqrt{Q}/(\lambda_1-\lambda_2)$. The absorbed energy $E(t)=G\int_0^t|B|^2dt'$ then has a closed form. Since $E$ increases strictly, the threshold time $T$ defined by $E(T)=K$ is unique, and I find it by bisection to machine precision; a channel never fires if $E(\infty)\le K$. A direct integration of the equations (eighth-order Runge--Kutta, relative tolerance $10^{-11}$) agrees to nine significant figures or better in three test cases. An earlier version of this calculation integrated $E$ on a logarithmic time grid with $0.8\%$ steps; its threshold times were off by up to $0.7\%$, and its results are superseded by those below.

\paragraph{Results (computed; $G=0.1$, $\gamma=0$, $S_0=1$ unless stated).} Single-party probabilities are exact integrals over all Haar boundaries (quadrature on $2.25\times10^6$ equal cells of the simplex, converged to $10^{-5}$). CGLMP values use $10^5$ boundaries per setting (standard error about $0.003$).

\begin{center}
\small
\begin{tabular}{>{\raggedright}p{0.25\textwidth}>{\raggedright}p{0.30\textwidth}>{\raggedright\arraybackslash}p{0.37\textwidth}}
\toprule
Quantity & Setting & Result\\
\midrule
$P$ for $Q=(0.5,0.3,0.2)$, $K=10^{-2}$ & $\alpha=1,3,10,30,100,300$ & $0.645,\ 0.728,\ 0.527,\ 0.507,\ 0.506,\ 0.505$\\
Large-$\alpha$ limit of $P$ & $\alpha=1000$; $K=10^{-2},10^{-3},10^{-4}$ & $0.5053,\ 0.5005,\ 0.5001$\\
Tuning & $\alpha=100$; $\gamma=-100,-10,10,100$ & $0.526,\ 0.507,\ 0.504,\ 0.492$\\
Rare record, $Q=(0.9,0.08,0.02)$ & $\alpha=100$; $K=10^{-2}$, $10^{-3}$ & $P_3=0.0002$, $0.0187$\\
CGLMP $I_3$ (QM $2.873$; race with the same boundaries $2.869$) & $\alpha S_0=100$; $K=10^{-3},10^{-4},10^{-5}$ & $2.936$, $2.931$, $3.037$\\
 & $\alpha S_0=1000$; $K=10^{-3},10^{-4},10^{-5}$ & $2.896$, $2.872$, $2.869$\\
Decision time $G\,T^*$ (median) & $\alpha S_0=30$; $100$ & dynamics $7.86$, $96.5$; law $8.41$, $94.2$\\
50/50 beam splitter, no collapse & $\alpha S_0=100$, $K=10^{-3}$ & both detectors fire for every photon; median $T_2/T_1=3.13$\\
\bottomrule
\end{tabular}
\end{center}

\paragraph{Depletion (computed).} This comparison predates the exact threshold calculation; its undepleted column used the time-grid method, whose effect ($\le0.7\%$ in $T$) is below the sampling error here. I integrated the full nonlinear system ($A$, $S_+$, $S_-$ and the absorbed energy) with fourth-order Runge--Kutta, with step $0.1/(\text{fastest rate})$. Energy $|A|^2+|S_+|^2+|S_-|^2+E_{\rm abs}$ is conserved to $3\times10^{-7}$. The comparison below uses the same boundaries ($10^4$ samples, standard error $0.005$):

\begin{center}
\begin{tabular}{lll}
\toprule
Case & full nonlinear & undepleted\\
\midrule
$\alpha S_0=10$, $K=10^{-2}$ & $(0.557,0.282,0.161)$ & $(0.531,0.291,0.178)$\\
$\alpha S_0=10$, $K=10^{-3}$ & $(0.558,0.283,0.159)$ & $(0.543,0.284,0.173)$\\
$\alpha S_0=30$, $K=10^{-3}$ & $(0.512,0.296,0.192)$ & $(0.509,0.296,0.195)$\\
$\alpha=1$, $S_0=10$, $K=10^{-2}$ & $(0.531,0.291,0.179)$ & $(0.531,0.291,0.178)$\\
\bottomrule
\end{tabular}
\end{center}

\paragraph{Fate in the jump rate (computed).} With jump rates $\propto Q_m/w_m$ and a typical boundary, $P(m)=E[(Q_m/E_m)/\sum_j Q_j/E_j]$. This gives $(0.7,0.3)\to(0.639,0.361)$ and $(0.5,0.3,0.2)\to(0.448,0.315,0.238)$; without the boundary the jumps give Born weights. Independent local fabrics, $w_{ab}=|u_a|^2|v_b|^2$, give a CGLMP value of $3.69$.

\section{Quantum-jump checks}
\paragraph{Two cavities.} $H=\tfrac12\delta(|A\rangle\langle A|-|B\rangle\langle B|)+J(|A\rangle\langle B|+\text{h.c.})$, with $J=1$, $\delta=0.5$ and decay rates $\kappa_A=0.3$, $\kappa_B=1.2$. Hazards are $h_m=\kappa_m|c_m|^2/\|c\|^2$ from the no-jump evolution. One-shot selection used 81 time bins per channel (width $0.25$ up to $t=20$, plus one tail bin) and $10^5$ boundaries.

\paragraph{$\Lambda$ atom.} The basis is $\{|e\rangle,|g_1\rangle,|g_2\rangle\}$, with $H=\Delta_1|g_1\rangle\langle g_1|+\Delta_2|g_2\rangle\langle g_2|+\tfrac12\Omega_1(|e\rangle\langle g_1|+\text{h.c.})+\tfrac12\Omega_2(|e\rangle\langle g_2|+\text{h.c.})$, $\Omega=(1,0.6)$, $\Delta=(0.3,-0.5)$, and jump operators $\sqrt{\gamma_j}|g_j\rangle\langle e|$ with $\gamma=(1,0.5)$. The Poisson boundary is drawn on $[0,T]\times[0,\gamma_j]$ for each channel ($T=1.6\times10^6$). Points are accepted by Eq.~(5) of the main text. The estimator for $g^{(2)}_{ij}(\tau)$ counts all later clicks in channel $j$ within $12$ decay times of each click in channel $i$, in 48 bins. It is compared with $\rho_{ee}(\tau\,|\,g_i)/\rho_{ee}^{\rm ss}$ from the Liouvillian, averaged over each bin.

\begin{center}
\begin{tabular}{lllll}
\toprule
$\chi^2$ (48 bins) & $g^{(2)}_{11}$ & $g^{(2)}_{12}$ & $g^{(2)}_{21}$ & $g^{(2)}_{22}$\\
\midrule
boundary, seed 111 & 71.9 & 46.6 & 50.9 & 52.0\\
boundary, seed 112 & 39.8 & 38.7 & 46.5 & 50.5\\
boundary, seed 113 & 46.1 & 41.8 & 41.6 & 55.0\\
standard quantum jumps & 35.4 & 35.4 & 37.8 & 51.3\\
\bottomrule
\end{tabular}
\end{center}
The bins are correlated, because the same source clicks contribute to all of them, so these $\chi^2$ values are indicative. The emission rates per channel over the three boundaries are $(0.15214,0.07638)$, $(0.15208,0.07621)$ and $(0.15195,0.07632)$, against $(0.15238,0.07619)$ from the master equation.

\paragraph{Uniqueness example (computed).} With $Z\sim\mathrm{Exp}(2)$, a fair winner $J$, $E_J=Z$ and $E_{\rm other}=Z+1$: for hazards $(1,1)$ the result is $P_1=0.4997$ with mean first time $0.5003$ (exact $0.5$, $0.5$). For hazards $(1,2)$ it is $0.4321$ and $0.358$ (exact $0.333$, $0.333$), and for $(1,5)$ it is $0.197$ and $0.179$ (exact $0.167$, $0.167$). Independent unit exponentials reproduce all three cases.

\paragraph{Refinement (computed).} $G=-\ln(1-F)$ for Gamma clocks of shape $a$ (mean one): for $a=0.98$, $G(1)=1.0035$, $10G(0.1)=1.0387$ and $100G(0.01)=1.0846$; for $a=1.02$, $0.9966$, $0.9630$ and $0.9222$; for $a=1$ all three equal $1$.

\section{NIST data: files, extraction and validation}\label{sec:nist}
\paragraph{Files.} I used the HDF5 files \texttt{processed\_compressed/hdf5/2015\_09\_18/\{02\_54, 03\_43, 19\_45, 23\_55\}} and \texttt{2015\_09\_19/\{00\_25, 02\_31\}} from the NIST Bell-test repository. Each contains \texttt{alice/settings} and \texttt{bob/settings} (one byte per trial, values 1 and 2), \texttt{alice/clicks} and \texttt{bob/clicks} (16-bit masks, bit $k$ for laser slot $k$), \texttt{badSyncInfo}, and configuration values. The datasets are contiguous and uncompressed. I read them with \texttt{h5read} in MATLAB. Each reassembled file was checked against an MD5 checksum computed on the original.

\paragraph{Trials.} The analysed total is $1\,032\,279\,220$ trials. The runs have $107\,109\,596$ (03\_43), $203\,681\,462$ (02\_54), $182\,659\,855$ (19\_45), $178\,801\,331$ (23\_55), $177\,865\,761$ (00\_25) and $182\,161\,215$ (02\_31) trials. In run 02\_54 the settings arrays are longer than the click arrays ($213\,469\,615$ and $213\,469\,608$ against $203\,681\,462$); I used the common initial segment, which reproduces NIST's counts. Two trials of run 03\_43 have Alice setting 3 and were dropped.

\paragraph{Validation (measured).} For clicks in slots 3--7, my counts agree with NIST's tables (``Peter's Data Calculations'') to within $0.06\%$ in every cell, and most $N_{++}$ and $N_{+0}$ cells agree to within a few counts. In run 03\_43 my total number of trials is larger by $0.07\%$. For run 03\_43, excluding the bad-sync intervals stored in the file (four intervals for Bob and five for Alice, of between 42 and 7770 trials each) removes $19\,957$ of the $77\,397$ excess trials. Neither dropping the remaining excess from the start nor from the end of the run reproduces the tables exactly, so NIST's remaining exclusion rule is not recorded in the files. Summed over the six runs (slots 1--9), my click cells exceed NIST's by $1.5\times10^{-4}$ to $5.2\times10^{-4}$ in relative terms.

\section{Clock memory}
\paragraph{Model.} The clocks of successive trials form a complex-Gaussian AR(1) sequence, $z^{(n)}=\rho z^{(n-1)}+\sqrt{1-\rho^2}\,\xi^{(n)}$, for every record. For a rare click record (probability $p\ll1$), click occurs when $E_c<pE_{nc}/(1-p)$. The Kibble bivariate exponential density at the origin, $1/(1-\rho^2)$, then gives $R_1\simeq2\rho^2/(1-\rho^2)$ (derived). Simulations with $2\times10^7$ trials give, for $p=0.005$ and $\rho=0.1,0.2,0.3$: $R_1=0.002\pm0.045$, $0.083\pm0.045$ and $0.191\pm0.045$, against $0.020$, $0.083$ and $0.198$. For $p=0.02$, finite-$p$ corrections reach about $10\%$ at $\rho=0.3$. In the NIST data $p\approx1.4\times10^{-3}$.

\paragraph{Statistic and likelihood.} $x_n=1$ if a party clicked in any slot in trial $n$. For each run and party, $O$ is the number of pairs $(n,n+1)$ with $x_n=x_{n+1}=1$. The expectation is $E=\sum_b(n_b-1)p_b^2$ over blocks of $10^6$ trials with local click fraction $p_b$, which removes slow rate drifts. The model is $O\sim\mathrm{Poisson}(E(1+R_1))$, and lag 1 was fixed before looking at the data.

\begin{center}
\begin{tabular}{lcccccc}
\toprule
$R_1$ & 03\_43 & 02\_54 & 19\_45 & 23\_55 & 00\_25 & 02\_31\\
\midrule
Alice & $+0.033(68)$ & $-0.098(53)$ & $+0.048(53)$ & $-0.136(56)$ & $+0.109(56)$ & $+0.063(57)$\\
Bob & $-0.095(64)$ & $-0.011(50)$ & $+0.003(49)$ & $-0.079(50)$ & $+0.083(50)$ & $+0.001(52)$\\
\bottomrule
\end{tabular}
\end{center}

Combined, $R_1=-0.0059\pm0.0155$. The per-run scatter gives $\chi^2=23.2$ for 12 degrees of freedom, a dispersion of $1.93$. Scaling the error by $\sqrt{1.93}$ gives the 95\% limit $R_1<0.0296$, so $\rho<0.121$; this is the result quoted in the main text. The unadjusted 95\% Poisson limit is $R_1<0.0200$, so $\rho<0.100$. With the run-average rate in place of local rates the results are essentially the same ($R_1=-0.0046\pm0.0155$, $\rho<0.103$). The scan over lags 1--1000 gives $\chi^2=1062$ (Alice) and $1059$ (Bob) for 1000 lags ($p=0.09$). The largest $|z|$ values, $3.65$ at lag 177 and $3.46$ at lag 594, are consistent with the expected maximum of 1000 normal deviates. Detector recovery times are assumed to be much shorter than the $10~\mu$s trial spacing.

\section{Correlation between records: the \texorpdfstring{$\varepsilon$}{epsilon} likelihood}\label{sec:eps}
\paragraph{Records.} For each party, a photon passing the analyser at angle $\theta$ is detected with efficiency $\eta$. The primitive records are $|\theta\rangle|d\rangle$ (click), $|\theta\rangle|l\rangle$ (lost) and $|\theta_\perp\rangle|l\rangle$ (blocked), where $\{|d\rangle,|l\rangle\}$ is a fixed ancilla basis; $|\theta_\perp\rangle|d\rangle$ has zero weight. The pair records are the $16$ products of these vectors. A pair is present with probability $\mu$, and the vacuum record has weight $1-\mu$. The forward shares are $Q_{ij}=\mu|\langle w^A_i w^B_j|\psi\rangle|^2$, with $w_{\rm click}=\sqrt\eta\langle\theta|$, $w_{\rm lost}=\sqrt{1-\eta}\langle\theta|$ and $w_{\rm blocked}=\langle\theta_\perp|$.

\paragraph{Boundary model and rare-pair limit.} The boundary has covariance $(1-\varepsilon)I+\varepsilon uu^\dagger$ on the 16-dimensional pair space, with $u$ fixed and independent of the settings, and an independent unit clock for the vacuum record. Record $m$ is selected if $E_m/Q_m$ is the smallest ratio. When $\sum_mQ_m=\mu\ll1$, a pair record wins only when its clock is small, of order $\mu$. The probability is then governed by the density of $E_m$ at zero, $1/\sigma_m^2$, so $P(m)=Q_m/\sigma_m^2+O(\mu^2)$ with $\sigma_m^2=1-\varepsilon+\varepsilon|\langle m|u\rangle|^2$ (derived). Joint small values of two clocks contribute at higher order. A Monte Carlo check with $2\times10^7$ trials, $\mu=0.005$ and fitted NIST parameters gives $\chi^2=10.1/9$ ($\varepsilon=0$) and $8.5/9$ ($\varepsilon=0.3$) per record. Alice's click probability is $5.52\times10^{-4}$ by Monte Carlo against $5.57\times10^{-4}$ from the approximation ($1\%$ statistical error).

\paragraph{Exact finite-$\mu$ probabilities.} The approximation can be removed. Conditional on the shared amplitude $\eta$, with $s=|\eta|^2\sim{\rm Exp}(1)$, the pair clocks are independent, and $2E_m/(1-\varepsilon)$ is noncentral $\chi^2$ with two degrees of freedom and noncentrality $2\varepsilon s|\langle m|u\rangle|^2/(1-\varepsilon)$. Then
\begin{equation*}
P(m)=\mathbb{E}_s\int_0^\infty Q_m f_m(Q_mt\,|\,s)\prod_{j\neq m}S_j(Q_jt\,|\,s)\,e^{-Q_vt}\,dt ,
\end{equation*}
with $f$ and $S$ the clock density and survival function and $Q_v=1-\mu$. I evaluated this by Gauss--Laguerre quadrature (64 nodes in $s$, 96 in $t$). At $\varepsilon=0$ it reproduces $P(m)=Q_m$ to $4\times10^{-16}$. At the profile-likelihood points of six directions, the exact and approximate cell probabilities differ by at most $4.8\times10^{-5}$, $2.4\times10^{-4}$ and $9.9\times10^{-4}$ (relative) at $\varepsilon=0.01$, $0.05$ and $0.2$. The exact model raises $-2\ln L$ by $0.03$--$0.09$ at $\varepsilon=0.05$, $0.17$--$0.32$ at $0.1$ and $0.75$--$1.3$ at $0.2$. Those comparisons keep the nuisance parameters at the approximate-model optimum. I therefore re-optimised them under the exact model, at the two grid values of $\varepsilon$ that bracket each limit and at the profile minimum. I used Newton iterations, with a central-difference gradient of the exact $-\ln L$, the approximate-model Hessian and a backtracking line search; each point converged in one or two iterations. The exact profile then lies slightly below the approximate one. It differs by at most $0.03$ in $-2\ln L$ for $\varepsilon\le0.05$, and by $0.07$, $0.20$ and $0.34$ at $\varepsilon=0.15$, $0.2$ and $0.3$. Since the two models coincide at $\varepsilon=0$, the exact model changes the limits for these six directions by $-0.1\%$ to $+0.5\%$, and by $+7\%$ for the weakly constrained one (computed). The approximation is therefore not strictly conservative, but its effect is small compared with the spread between directions.

\paragraph{Likelihood.} For each setting pair $s$, the four counts $(N_{++},N_{+0},N_{0+},N_{00})$ are multinomial with probabilities from the model. The parameters are $\mu$, $\eta_A$, $\eta_B$, $r$ and the four angles. With $\varepsilon=0$ the fit to the combined counts (slots 1--9) gives $\mu=4.90\times10^{-3}$, $\eta_A=0.745$, $\eta_B=0.759$, $r=3.00$ (equivalently $1/r=0.33$ with $H\leftrightarrow V$) and angles $(-5.4^\circ,31.2^\circ,4.6^\circ,-33.0^\circ)$, with $\chi^2=3.8$ for 4 degrees of freedom. For each $\varepsilon$ on the grid $\{0,0.005,0.01,0.02,0.03,0.05,0.07,0.1,0.15,0.2,0.3\}$ the nuisance parameters were refitted (BFGS in unconstrained variables). The fits are continued from the $\varepsilon=0$ solution forward and then backward along the grid, and each grid point is then restarted from the best solutions at its neighbours until no value improves by more than $10^{-3}$ in $-2\ln L$. The one-sided 95\% limit is where $-2\Delta\ln L=2.71$, interpolated linearly on the grid. Three other parameter sets reproduce the $\varepsilon=0$ statistics exactly: all analyser angles reflected, $\theta\to-\theta$; $H$ and $V$ exchanged, $r\to1/r$ and $\theta\to\pi/2-\theta$; and both. They describe different analyser settings in the laboratory, and for $\varepsilon>0$ they act as the same model with $u$ replaced by a transformed direction. Because $u$ is sampled uniformly, the distribution of limits is the same for each of them; I use the one continued from the fit. Minimising over all four for each $u$ would instead give the weakest of four related directions.

\paragraph{Results (measured, direction-conditional).} For 64 random directions $u$ (table at the end of this section), the median limit is $0.054$, the interquartile range $0.035$--$0.11$ and the range $0.016$--$0.20$; three directions are not constrained within $\varepsilon\le0.3$. The median of 64 directions is itself uncertain: bootstrap resampling of the directions gives $0.047$--$0.082$ (68\%). With NIST's own aggregate tables in place of my counts, each limit changes by at most $0.002$. At the limit the fitted efficiencies move by less than $0.01$, $r$ by about $1\%$ and the angles by less than $0.4^\circ$; $\mu$ moves by $6\%$ typically and by at most $29\%$. The constraint comes almost entirely from no-signalling. Holding the other parameters at the $\varepsilon=0$ fit and using only the four relative marginal contrasts ($+0.0048\pm0.0044$, $+0.0013\pm0.0026$, $+0.0037\pm0.0044$, $-0.0039\pm0.0025$) gives limits that correlate with the full ones at $0.98$, with a median ratio of $1.04$. These limits apply to the stated model and the sampled directions only.

\paragraph{Instrumental nuisances (measured, direction-conditional).} The model above has no background clicks and at most one pair per trial. I tested both omissions with the same 64 directions and the same grid.
\begin{itemize}
\item Background clicks. Two free probabilities $b_A$ and $b_B$ per trial are added, combined with the pair outcome by an OR in each detector. The fit gives $b_A\approx b_B\approx1\times10^{-6}$, with unchanged $-\ln L$. The median limit is $0.054$ (interquartile range $0.037$--$0.11$); each limit changes by $0$ to $+23\%$, by $+1\%$ in the median.
\item Two pairs and background together. With probability $w_2=\mu^2$, a trial carries two independent pairs, each distributed as a single pair, and a detector clicks if either pair produces a click. This is single-mode thermal statistics, the largest two-pair fraction of a parametric source at given $\mu$; a many-mode source approaches the Poisson value $\mu^2/2$. The fit absorbs the extra pairs into slightly shifted nuisance parameters ($\mu=5.15\times10^{-3}$, $\eta_A=0.740$, $\eta_B=0.754$), with unchanged $-\ln L$. The median limit is $0.070$ (interquartile range $0.045$--$0.12$, range $0.020$--$0.25$, three directions unconstrained); each limit changes by $-13\%$ to $+94\%$, by $+13\%$ in the median. In this model the nuisance parameters are less well determined. In six directions the profile reaches solutions with efficiencies changed by $0.16$--$0.26$, which moves those limits by $-10\%$ to $+52\%$ relative to a single forward continuation from $\varepsilon=0$.
\end{itemize}
Within the two-pair model the race is applied to each pair separately. A boundary prescription for several pairs that compete for one race is not specified by the model (assumed). Detector dead time, afterpulsing and timing jitter are not modelled; the slot window (1--9) is NIST's. The loosening found here (median $13\%$) applies to these two instrumental extensions only. It is not a complete uncertainty budget for all detector effects.

\begin{center}
\small 95\% limits on $\varepsilon$ for the 64 directions $u$: own counts; with background; with background and two-pair emission. A dash means no limit for $\varepsilon\le0.3$.\\[4pt]
\footnotesize
\begin{tabular}{rlll@{\hspace{2.5em}}rlll}
\toprule
$u$ & own & +bg & +bg, 2 pairs & $u$ & own & +bg & +bg, 2 pairs\\
\midrule
1 & 0.039 & 0.039 & 0.044 & 33 & 0.092 & 0.093 & 0.091\\
2 & 0.016 & 0.019 & 0.020 & 34 & 0.100 & 0.100 & 0.103\\
3 & 0.110 & 0.112 & 0.124 & 35 & 0.042 & 0.042 & 0.049\\
4 & 0.039 & 0.040 & 0.045 & 36 & 0.070 & 0.074 & 0.090\\
5 & 0.032 & 0.033 & 0.040 & 37 & 0.031 & 0.032 & 0.035\\
6 & 0.204 & 0.204 & 0.238 & 38 & 0.111 & 0.116 & 0.123\\
7 & -- & -- & -- & 39 & 0.130 & 0.132 & 0.135\\
8 & 0.051 & 0.051 & 0.095 & 40 & 0.017 & 0.017 & 0.021\\
9 & 0.041 & 0.043 & 0.079 & 41 & 0.023 & 0.023 & 0.027\\
10 & 0.049 & 0.050 & 0.050 & 42 & -- & -- & --\\
11 & 0.038 & 0.038 & 0.045 & 43 & 0.128 & 0.130 & 0.137\\
12 & 0.020 & 0.021 & 0.027 & 44 & 0.039 & 0.040 & 0.037\\
13 & 0.086 & 0.087 & 0.098 & 45 & 0.124 & 0.124 & 0.201\\
14 & 0.100 & 0.100 & 0.117 & 46 & 0.045 & 0.045 & 0.048\\
15 & 0.088 & 0.089 & 0.103 & 47 & 0.034 & 0.036 & 0.047\\
16 & 0.024 & 0.024 & 0.026 & 48 & 0.185 & 0.192 & 0.246\\
17 & 0.042 & 0.051 & 0.046 & 49 & 0.107 & 0.107 & 0.117\\
18 & 0.041 & 0.047 & 0.050 & 50 & 0.037 & 0.037 & 0.050\\
19 & 0.024 & 0.025 & 0.025 & 51 & 0.032 & 0.032 & 0.049\\
20 & 0.023 & 0.023 & 0.038 & 52 & 0.112 & 0.113 & 0.117\\
21 & 0.159 & 0.159 & 0.158 & 53 & 0.090 & 0.090 & 0.078\\
22 & 0.105 & 0.105 & 0.107 & 54 & 0.027 & 0.027 & 0.042\\
23 & 0.159 & 0.161 & 0.155 & 55 & 0.102 & 0.101 & 0.107\\
24 & 0.105 & 0.105 & 0.132 & 56 & 0.050 & 0.050 & 0.055\\
25 & 0.022 & 0.022 & 0.029 & 57 & 0.113 & 0.113 & 0.125\\
26 & 0.078 & 0.078 & 0.084 & 58 & 0.094 & 0.095 & 0.141\\
27 & 0.053 & 0.053 & 0.053 & 59 & 0.019 & 0.022 & 0.024\\
28 & -- & -- & -- & 60 & 0.130 & 0.130 & 0.146\\
29 & 0.154 & 0.154 & 0.170 & 61 & 0.104 & 0.104 & 0.099\\
30 & 0.036 & 0.038 & 0.054 & 62 & 0.055 & 0.055 & 0.054\\
31 & 0.036 & 0.042 & 0.052 & 63 & 0.054 & 0.055 & 0.061\\
32 & 0.024 & 0.024 & 0.032 & 64 & 0.026 & 0.026 & 0.025\\
\bottomrule
\end{tabular}
\end{center}

\section{Whole-history race: exact probabilities}\label{sec:history}
\paragraph{Construction.} The record space is spanned by $|o_1\rangle|s_2\rangle|o_2\rangle$, with $o_1,o_2\in\{0,1\}$ and $s_2\in\{z,x\}$ (dimension 8). One Haar boundary gives eight Dirichlet-distributed shares $w_r$. I represent them as $w_r=E_r/\sum_{r'}E_{r'}$ with independent unit exponentials $E_r$. The common scale cancels from every one-shot comparison (Sec.~\ref{sec:proofs}), so only the $E_r$ enter below; no real-time scale is implied (cf.\ Sec.~\ref{sec:proofs}). A strategy $S=(s_2(0),s_2(1))$ allows the histories $(o_1,s_2(o_1),o_2)$ with $Q=p_{o_1}P(o_2|o_1,s_2)$, where $p_0=\cos^2(\pi/8)$ and $p_1=\sin^2(\pi/8)$. Repeating $z$ gives $o_2=o_1$; measuring $x$ gives $o_2=0,1$ with probability $1/2$ each. The selected history minimises $E_r/Q_r$ over the allowed records. The same eight $E_r$ are used for every strategy: this is the identification of boundary variables across strategies (assumed).

\paragraph{Branch times.} Write $A_{o_1}^{s}=\min_{o_2}E_{(o_1,s,o_2)}/Q_{(o_1,s,o_2)}$ for the race time of branch $o_1$ under setting $s$. With $z$, the single history has rate $p_{o_1}$. With $x$, the two histories have rate $p_{o_1}/2$ each, so the minimum again has rate $p_{o_1}$. Hence $A_{o_1}^s\sim{\rm Exp}(p_{o_1})$ for both settings. Times built from disjoint records are independent: $A_{o_1}^z$ and $A_{o_1}^x$ use different records and are independent. The first outcome is the branch with the smaller time.

\paragraph{Probabilities (derived).} Compare two strategies. If they use the same setting in branch $o_1=0$ and different settings in branch $1$, they share $A_0\sim{\rm Exp}(p_0)$ and have independent $B,C\sim{\rm Exp}(p_1)$ in branch 1. The first outcomes differ when $A_0$ lies between $B$ and $C$:
\begin{equation*}
P_{\rm diff}=2\int_0^\infty p_0e^{-p_0a}\,(1-e^{-p_1a})\,e^{-p_1a}\,da=2p_0\Big[\frac{1}{p_0+p_1}-\frac{1}{p_0+2p_1}\Big]=\frac{2p_0p_1}{p_0+2p_1}=0.2181 .
\end{equation*}
Exchanging the branches gives $2p_0p_1/(p_1+2p_0)=0.1349$. If the settings differ in both branches, all four times are independent, and $P_{\rm diff}=P(A<B)P(C<A')+P(B<A)P(A'<C)=2p_0p_1=0.2500$. For the counterfactual case, the joint probability of $o_1=0$ under the first strategy and $o_1=1$ under the second is $P(A_0<B,\,C<A_0)=p_0p_1/(p_0+2p_1)$. Dividing by $P(o_1=0)=p_0$ gives $p_1/(p_0+2p_1)=0.1277$. Monte Carlo with $2\times10^6$ boundaries gives $0.2497$, $0.2178$, $0.1350$ and $0.1278$.

\paragraph{Scope.} These numbers are properties of this identification, not predictions of quantum mechanics. Independent boundaries for different strategies would give $P_{\rm diff}=2p_0p_1$ for every pair. A coupling that gives the two branch-1 alternatives the same time ($C=B$) removes the dependence entirely, with every Born frequency unchanged. This is the non-anticipating case.

\section{Code index}\label{sec:code}
\begin{center}
\small
\begin{tabular}{>{\raggedright}p{0.42\textwidth}>{\raggedright\arraybackslash}p{0.5\textwidth}}
\toprule
Item & MATLAB script\\
\midrule
Race and Gamma-scale checks & scale\_and\_theorem.m\\
Product rule, CHSH & product\_rule.m\\
Triad: exact threshold times; Table S1; Fig.~1 & triad\_exact.m, triad\_table.m; compute\_fig1.m, plot\_fig1.m\\
Depletion & ka\_full\_corr.m\\
Boundary in the jump rates & quantum\_floor.m\\
Cavities, Fig.~2 & cavity\_figdata.m; compute\_fig2.m, plot\_fig2.m\\
$\Lambda$ atom, Fig.~3; control & poisson\_boundary.m, mcwf\_control.m; compute\_fig3.m, plot\_fig3.m\\
Uniqueness, refinement & uniqueness.m, decay\_v2.m\\
NIST extraction and validation & nist\_counts\_memory.m\\
Clock memory & nist\_memory.m, memory\_map.m\\
$\varepsilon$ likelihood (own counts or NIST tables); rare-pair check & eps\_likelihood.m; rare\_pair\_check.m\\
$\varepsilon$: background, two-pair; exact $\mu$ & eps\_likelihood\_nuis.m; exact\_mu.m, exact\_reprofile.m\\
Serial bits (AR(1)), cross-correlation & serial.m, cross.m\\
Whole-history race, free later settings & history\_race.m\\
\bottomrule
\end{tabular}
\end{center}

\paragraph{Package and software.} The scripts use base MATLAB with the Statistics and Machine Learning Toolbox, and read the NIST files with \texttt{h5read}. Random seeds are fixed in every script. Monte Carlo values agree with those quoted here within their statistical errors, not digit by digit. The 64 directions $u$ of the $\varepsilon$ analysis and the limits of Sec.~\ref{sec:eps} are supplied as data files (\texttt{figure\_data/eps\_directions.csv}, \texttt{eps\_limits.csv}), so the limits can be compared direction by direction. The MATLAB scripts use Nelder--Mead (\texttt{fminsearch}) in place of BFGS; in the weakly constrained directions this can move a limit by a few per cent.

\paragraph{Reproduction.} (i) Download the six \texttt{.build.hdf5} files listed in Sec.~\ref{sec:nist}. (ii) Set the data folder in \texttt{nist\_counts\_memory.m} and \texttt{nist\_memory.m}, and run them; the counts must match NIST's spreadsheets. (iii) Run the $\varepsilon$ scripts, which contain the counts. (iv) For each figure, run \texttt{compute\_fig}$n$\texttt{.m} and then \texttt{plot\_fig}$n$\texttt{.m}; \texttt{figure\_data/} already holds the numbers used in the paper. The archive's \texttt{README.md} gives the order and expected outputs.